\documentclass[journal]{IEEEtran}
\usepackage{amsmath,amsfonts,amssymb,amsthm,bm}
\usepackage{algorithm}
\usepackage{algpseudocode}
\usepackage{array}
\usepackage{textcomp}
\usepackage{url}
\usepackage{hyperref}
\usepackage{verbatim}
\usepackage{graphicx}
\usepackage{cite}
\usepackage{float}
\usepackage{xcolor}
\usepackage{booktabs,microtype}

\usepackage{tikz}
\usepackage{tikzscale}
\usetikzlibrary{calc}
\usetikzlibrary{positioning}
\usetikzlibrary{arrows}
\usetikzlibrary{arrows.meta}
\usetikzlibrary{matrix}
\usetikzlibrary{shapes}

\newtheorem{theorem}{Theorem}

\newtheorem{lemma}{Lemma}
\begin{document}

\title{Matching Diffuse Energy Exchange in Coupled Rooms with Grouped Feedback Delay Networks}

\author{Orchisama Das, Sebastian J. Schlecht, \IEEEmembership{Senior Member, IEEE}, H\"{u}seyin Hac\i habibo\u{g}lu \IEEEmembership{Senior Member, IEEE} and Zoran Cvetkovi\'c, \IEEEmembership{Fellow, IEEE}
\thanks{This work was supported by the Engineering and Physical Sciences Research Council (EPSRC) under the `Challenges in Immersive Audio Technologies' grant EP/X032981/1.}
\thanks{O. Das and Z. Cvetkovi\'c are with the Dept. of Engineering at King's College London (email: orchisama.das@kcl.ac.uk, zoran.cvetkovic@kcl.ac.uk), S. J. Schlecht is with the Dept. of Multimedia and Signal Processing at the Friedrich-Alexander-Universität Erlangen-Nürnberg, Germany (email: sebastian.schlecht@fau.de), and H. Hac\i habibo\u{g}lu is with the Graduate School of Informatics at the Middle East Technical University, Turkey (email: hhuseyin@metu.edu.tr)}}



\maketitle

\begin{abstract}
Statistical acoustics (SA) models diffuse energy exchange between weakly coupled rooms, whereas auralisation requires pressure-domain processing.  In this paper we develop a systematic approach to translating energy-domain coupling modelled by SA to a pressure-domain delay network that emulates the coupling behaviour. To this end, we derive a physics-inspired Grouped Feedback Delay Network (GFDN) by matching its expected energy dynamics to that of the underlying SA model. Exact matching of the energy dynamics of the GFDN and the corresponding SA   requires the aggregate delays of GFDN groups to be proportional to  the volumes of the corresponding rooms. For the pressure-domain GFDN to realise these energy dynamics, two further statistical conditions must be satisfied: locally uniform delay-cell second moments within each GFDN group, and negligible inter-group cross-correlation terms. 
Under these  assumptions, we show that the orthonormal coupling matrix can be exactly designed to match the SA predicted coupling behaviour for the $2$-room case and up to leading order for the $N$-room case.
Controlled three-room experiments investigate the effects of intra-group feedback matrix modulation, source rooms and initialisation strategies. Across the tested lossless cases, time-varying intra-group mixing reduces ensemble-mean trajectory errors from approximately 11--16 to 0.1--0.4 percentage points of initial energy. 
The results demonstrate approximate emulation of SA energy envelopes under the stated closure assumptions. The resulting GFDN can be used for efficient auralisation of coupled room acoustics in extended reality (XR) applications and gaming.

\end{abstract}


\section{Introduction}
\label{sec:intro}

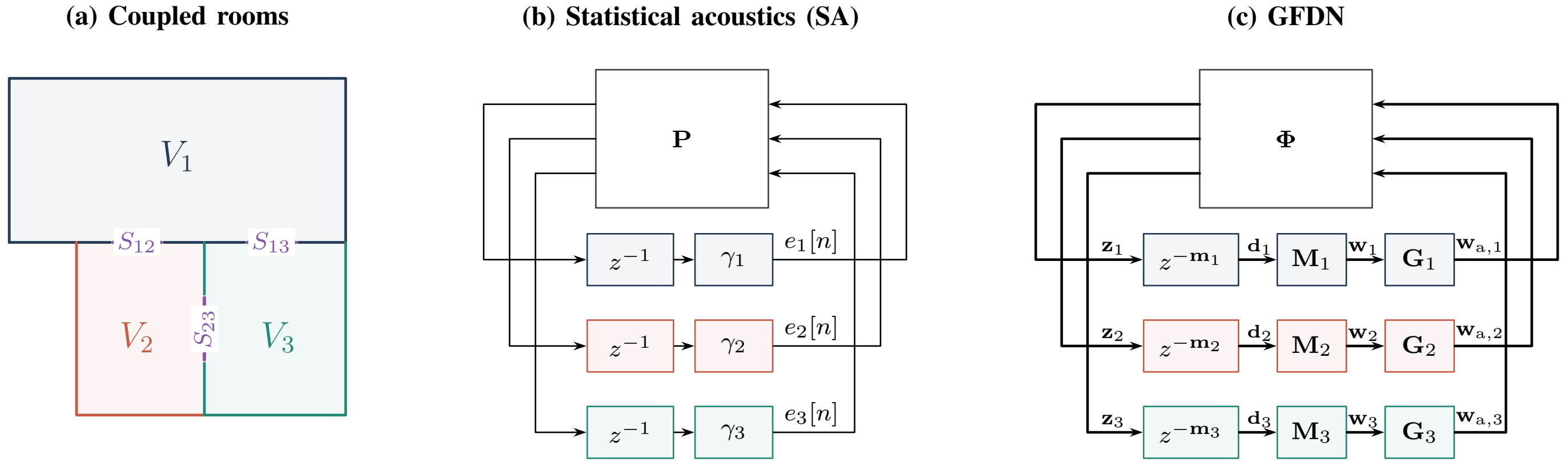
\begin{figure*}[t]
  \centering
  \begin{tikzpicture}[x=1mm,y=1mm,
  font=\fontsize{8}{9.3}\selectfont,
  line width=.5pt,line cap=round,line join=round,
  croarr/.style={-{Stealth[length=1.5mm,width=1mm]}},
  crovector/.style={line width=.85pt},
  croblock/.style={draw=black!75,fill=white,inner sep=1mm,minimum height=6mm},
  croheading/.style={font=\bfseries\fontsize{9}{10.5}\selectfont},
  croone/.style={draw=croRoomOne,fill=croRoomOne!5},
  crotwo/.style={draw=croRoomTwo,fill=croRoomTwo!6},
  crothree/.style={draw=croRoomThree,fill=croRoomThree!6}]
\definecolor{croRoomOne}{HTML}{263B56}
\definecolor{croRoomTwo}{HTML}{C65C44}
\definecolor{croRoomThree}{HTML}{248879}
\definecolor{croAperture}{HTML}{8556A8}

\path[use as bounding box] (-1,30) rectangle (179,89);
\node[croheading] at (19.5,86) {(a) Coupled rooms};
\node[croheading] at (79,86) {(b) Statistical acoustics (SA)};
\node[croheading] at (148,86) {(c) GFDN};

\begin{scope}[xscale=.78]
\path[fill=croRoomOne!5] (0,60) rectangle (50,79);
\path[fill=croRoomTwo!6] (10,40) rectangle (29,60);
\path[fill=croRoomThree!6] (29,40) rectangle (50,60);
\draw[croRoomOne,line width=.9pt] (0,60) -- (0,79) -- (50,79) -- (50,60);
\draw[croRoomOne,line width=.9pt] (0,60) -- (15,60) (23,60) -- (35,60) (43,60) -- (50,60);
\draw[croRoomTwo,line width=.9pt] (10,60) -- (10,40) -- (29,40);
\draw[croRoomThree,line width=.9pt] (29,40) -- (50,40) -- (50,60);
\draw[croRoomThree,line width=.9pt] (29,40) -- (29,46) (29,54) -- (29,60);
\node[text=croRoomOne,font=\large] at (25,70) {$V_1$};
\node[text=croRoomTwo,font=\large] at (19,49) {$V_2$};
\node[text=croRoomThree,font=\large] at (40,49) {$V_3$};
\draw[croAperture,line width=1.1pt] (15.4,60) -- (22.6,60);
\draw[croAperture,line width=1.1pt] (35.4,60) -- (42.6,60);
\draw[croAperture,line width=1.1pt] (29,46.4) -- (29,53.6);
\node[text=croAperture,fill=white,inner sep=.4mm] at (19,60) {$S_{12}$};
\node[text=croAperture,fill=white,inner sep=.4mm] at (39,60) {$S_{13}$};
\node[text=croAperture,fill=white,inner sep=.4mm,rotate=90] at (29,50) {$S_{23}$};

\end{scope}

\begin{scope}[xshift=-10mm]
\node[croblock,minimum width=20mm,minimum height=16mm] (croP) at (88,72)
  {$\mathbf P$};
\foreach \i/\yy/\port/\xx/\rr/\sty in
  {1/58/76/65/114/croone,2/48/72/68/111/crotwo,3/38/68/71/108/crothree} {
  \node[croblock,\sty,minimum width=10mm]
    (croED\i) at (82,\yy) {$z^{-1}$};
  \node[croblock,\sty,minimum width=9mm]
    (croEG\i) at (94,\yy) {$\gamma_{\i}$};

  \draw[croarr]
    (78,\port) -- (\xx,\port) |- (croED\i.west);
  \draw[croarr]
    (croED\i.east) -- (croEG\i.west);
  \draw[croarr]
    (croEG\i.east) -- (\rr,\yy)
    -- (\rr,\port) -- (98,\port);

  \node[anchor=south,inner sep=.6mm]
    at (103,\yy) {$e_{\i}[n]$};
}
\end{scope}

\begin{scope}[xshift=-5mm]
\node[croblock,minimum width=20mm,minimum height=16mm] (croPhi) at (153,72)
  {$\mathbf\Phi$};
\foreach \i/\yy/\port/\xx/\rr/\sty in
  {1/58/76/124/184.5/croone,2/48/72/127/181.5/crotwo,3/38/68/130/178.5/crothree} {
  \node[croblock,\sty,minimum width=11mm]
    (croPD\i) at (142,\yy) {$z^{-\mathbf m_{\i}}$};
  \node[croblock,\sty,minimum width=8mm]
    (croPG\i) at (156,\yy) {$\mathbf M_{\i}$};
  \node[croblock,\sty,minimum width=8mm]
    (croM\i) at (168.5,\yy) {$\mathbf G_{\i}$};

  \draw[crovector,croarr]
    (143,\port) -- (\xx,\port) |- (croPD\i.west);
  \draw[crovector,croarr]
    (croPD\i.east) -- (croPG\i.west);
  \draw[crovector,croarr]
    (croPG\i.east) -- (croM\i.west);
  \draw[crovector,croarr]
    (croM\i.east) -- (\rr,\yy)
    -- (\rr,\port) -- (163,\port);

  \node[anchor=south,inner sep=.5mm,font=\fontsize{7}{8}\selectfont]
    at (133,\yy) {$\mathbf z_{\i}$};

    \node[anchor=south,inner sep=.5mm,font=\fontsize{6}{8}\selectfont]
    at (150,\yy) {$\mathbf d_{\i}$};

    \node[anchor=south,inner sep=.5mm,font=\fontsize{7}{8}\selectfont]
    at (162,\yy) {$\mathbf w_{\i}$};

  \node[anchor=south,inner sep=.5mm,font=\fontsize{7}{8}\selectfont]
    at (175.5,\yy) {$\mathbf w_{\mathrm{a},{\i}}$};
}
\end{scope}
\end{tikzpicture}
  \caption{Overview of the construction. (a) Room volumes $V_i$ and aperture areas $S_{ij}$ define the coupled-room geometry. (b) Statistical acoustics (SA) evolves the room energy densities $e_i[n]$ through the transition matrix $\mathbf P$, one-sample delays and attenuation, $ \Gamma_i$. (c) The grouped feedback delay network (GFDN) uses $K$ delay lines per room, orthogonal intra-group mixing $\mathbf M_i[n]$, absorption matrix $\mathbf G_i$, and lifted inter-group coupling $\tilde{\mathbf\Phi}=\mathbf\Phi\otimes\mathbf I_K$. Bold paths carry $K$ channels. Unlabelled input arrows feed summing nodes in both models. In the GFDN, $\mathbf d_i[n]$ denotes the raw delay-output vector, $\mathbf w_i[n]$ the signal after intra-group mixing, $\mathbf w_{\mathrm a, i}[n]$ the signal after attenuation. The SA correspondence uses the statistical closure derived in the text.}
  \label{fig:sa-gfdn-overview}
\end{figure*}
Auralisation of room acoustics is a cornerstone of virtual acoustics and immersive audio systems used in eXtended Reality (XR) applications. The environments to be auralised typically comprise interconnected spaces exhibiting non-exponential, multi-slope energy decays~\cite{xiang2009investigation,gotz2023common} 
arising from acoustic energy exchange between coupled volumes. 
%
Listeners are sensitive to attributes of non-exponential (e.g.~double-slope) energy decays produced by coupled volumes. For example, the just noticeable difference (JND) is about 10\% for the relative area of the coupling aperture and 4 to 7\% for the decay time of the early slope of the decay. Late decay time can also be resolved, albeit more coarsely at 20 to 40\%, without significant dependence on the source material~\cite{luizardPerceptualThresholdsRealistic2015}. While the differences between single- and double-slope decays are audible in running music~\cite{ermannDoubleSlopedDecay2007}, their subjective strength and direction depend on the material and degree of the coupling between the rooms. For example, moderate double-slope decays were preferred over single-slope decays for solo instruments and choir but not for an orchestra~\cite{luizardPerceivedSuitabilityReverberation2015}, and strong double-slope effects were the least preferred overall~\cite{bradleyEffectsSimpleCoupled2005}. Therefore, a plausible rendering of reverberation for multi-room settings requires the precise control of the coupling parameters to enable a sufficiently accurate modelling of the non-exponential decay. In the context of interactive XR, devising a computationally efficient model of inter-room energy exchange while supporting a sufficiently high update rate at the same time becomes the main challenge.

Delay-network reverberators are widely used for auralisation in XR because their recursive structure naturally emulates the successive reflections of sound in a room, avoiding the need for computationally expensive convolution with room impulse responses (RIRs). This enables efficient auralisation of dry source signals while supporting dynamic parameter updates.
Feedback Delay Networks (FDNs) \cite{jot1991digital} and Grouped Feedback Delay Networks (GFDNs) ~\cite{das2021grouped,Das_Schlecht_De_Sena_2023},
an extension of FDNs for modelling coupled spaces, can produce perceptually convincing late reverberation. However, they lack a physically motivated parameterisation. This limitation can, in principle, be addressed through differentiable GFDNs, which enable network parameters to be learned from measured room impulse responses (RIRs) \cite{das2026differentiableicassp,das2026differentiable}, but that requires a dense set of  RIRs for successful position-dependent training and their generalisation to unseen geometries is still an open problem.
Scattering Delay Network (SDN) architectures 
 \cite{DeSena2015}, on the other hand, derive their parameters from room geometry and physical properties. However, their extensions to coupled-volume acoustics have so far proved successful only over restricted parameter ranges
 \cite{atalay2021scattering,das2026scattering}.

An architecture based on parallel FDNs for real-time auralisation of complex interconnected spaces was recently developed \cite{scerbo2025efficient}.  Derived from an underlying Acoustic Radiance Transfer (ART) model \cite{Siltanen_Lokki_Kiminki_Savioja_2007}, the approach links the network parameters directly to room geometry. It relies on modal decomposition of the ART system \cite{Scerbo_Schlecht_Ali_Savioja_DeSena_2025_modeling} and auralisation of the most dominant modes, whose residues determine the input and output gains of the parallel FDNs. 
%
However, this approach has  important limitations, stemming from the fact the conversion from the ART energy-domain to FDN  pressure-domain representations is approximate, 
and finding network parameters requires computationally intensive ray tracing that must be repeated whenever the geometry or an aperture changes.

In this paper, we develop a principled approach to determining the GFDN coupling parameters that govern energy exchange between individual rooms, based on an underlying statistical acoustics (SA) model. While individual feedback delay networks (FDNs) provide compact pressure-domain representations of room acoustics, SA describes inter-room energy exchange in a remarkably concise and conceptually simple manner, in terms of room volumes, aperture areas and absorption characteristics. SA models have also been formulated as state-space power-flow systems for analysing coupled-room decay and evaluating reverberation time~\cite{Ohta1995SystemtheoreticalEvaluationMethod}.
We exploit this natural correspondence to derive the GFDN coupling parameters from the SA model, thereby linking the energy exchange between rooms to the pressure-domain dynamics of their individual FDNs. This provides a physically grounded, and extremely efficient means of modelling changes in room connectivity, such as variations in aperture configurations, through corresponding updates to the coupling parameters.

Our contributions are the following: (i) we establish an exact energy balance for the GFDN, under the explicitly stated assumption of diffuse acoustic energy within and between rooms; (ii) we derive a condition relating the energy stored in each FDN to the volume of its corresponding room, and use the rates of energy exchange predicted by SA to determine the coupling parameters between pairs of FDNs; (iii) we define closure assumptions needed to match the energy trajectory of the pressure-domain GFDN to SA; and (iv) we verify that the resulting GFDN reproduces the energy evolution predicted by the SA model, using diffuse initial conditions and controlled experiments to examine the effects of feedback mixing.

The paper is organised as follows. 
Section~\ref{sec:background} introduces the two models, Section~\ref{sec:sa_to_markov} gives the SA energy dynamics, and Section~\ref{sec:markov_to_gfdn} derives the GFDN design. Section~\ref{sec:eval} evaluates the resulting trajectories.

\section{Background}
\label{sec:background}

The aim of this paper is to construct a Grouped Feedback Delay Network (GFDN) whose inter-room energy exchange matches the predictions of an underlying statistical acoustics (SA) model, as illustrated in Figure~\ref{fig:sa-gfdn-overview}. This section first reviews the relevant aspects of GFDNs and then introduces the SA framework underlying our approach.

\subsection{Grouped feedback delay networks}
\label{ssec:gfdn}

Grouped Feedback Delay Networks (GFDNs) are artificial reverberators that can reproduce multi-slope decay observed in coupled rooms \cite{das2021grouped}. A GFDN architecture that  models the acoustics of a system of $N$ coupled rooms, consists of $N$ individual FDNs connected via a coupling matrix  $\mathbf{\Phi} \in \mathbb{R}^{N \times N}$,
as illustrated shown in Fig.~\ref{fig:sa-gfdn-overview}c. 

Each individual FDN, referred to as a {\sl group}, represents a single room with a unique energy decay profile. 
The $i^\text{th}$ FDN has $K_i$ delay lines, which include  positive integer delays $\mathbf{m}_i \in \mathbb{Z}_+^{K_i \times 1}$, and attenuation filters, $\mathbf{g}_i(z)$ (for simplicity, not shown in the figure), determined by the sampling frequency $f_s$ and frequency-dependent reverberation time in the $i^\text{th}$ room, $T_{60_i}(z)$,
\begin{equation}
\mathbf{g}_i(z)_\text{db} = \frac{-60 \  \mathbf{m}_i}{f_s T_{60_i}(z)}.
\end{equation}
Each group  has  also its own input and output gains, $\mathbf{b}_i, \mathbf{c}_i \in \mathbb{R}^{K_i \times 1}$, and a feedback matrix, $\mathbf{M}_i \in \mathbb{R}^{K_i \times K_i}$, which recirculates energy, mimicking the recursive reflection of sound in a room. These parameters determine the energy decay profiles of individual FDNs, whereas the exchange of energy between them and the resulting complex  decay curves is governed by the coupling matrix  $\mathbf{\Phi}$.  
The coupling matrix and the individual feedback matrix are designed to be orthonormal so that the coupling and energy recirculation is lossless, and energy loss is controlled by the attenuation filters. 

The main objective of this paper is to develop a method for deriving the coupling matrix of a GFDN operating in the pressure domain which ensures that the energy exchange between coupled rooms is consistent with the underlying physics, thereby enabling principled, physically grounded and efficient auralisation. To this end, we rely on statistical acoustics, the relevant models of which are reviewed next.


\subsection{Statistical acoustics for coupled volumes}
\label{ssec:statistical_acoustics}

SA represents the sound-field in each room by one time-dependent energy density~\cite{Ohta1995SystemtheoreticalEvaluationMethod}. It assumes a spatially homogeneous and directionally isotropic diffuse field~\cite{sabine1994collected}, with instantaneous exchange through apertures~\cite{cremer1984principles,kuttruff2012room}. The apertures must be sufficiently small for each room to retain this diffuse-field approximation. The SA model of coupled volumes describes coupled decay envelopes rather than within-room spatial variation or early reflections. Acoustic diffusion models retain spatial variation through partial differential equations~\cite{Billon_Valeau_Sakout_Picaut_2006}.

For two rooms R1 and R2, let $e_i$ denote energy per unit volume. Their densities obey the ordinary differential equations (ODEs)~\cite{cremer1984principles}
\begin{equation}
\begin{aligned}
\dot{e}_1(t)
&=
-\frac{cA_1}{4V_1}e_1(t)
-\frac{cS_{12}}{4V_1}
\left(e_1(t)-e_2(t)\right),\\
\dot{e}_2(t)
&=
-\frac{cA_2}{4V_2}e_2(t)
+\frac{cS_{12}}{4V_2}
\left(e_1(t)-e_2(t)\right).
\end{aligned}
\end{equation}
where $c$ is the speed of sound, $S_{12}$ is the connecting aperture area, $A_i\geq0$ is the equivalent absorptive area of room $i$, and $V_i>0$ is its volume. The extension to $N$ coupled rooms has the form~\cite{kuttruff2012room, Summers_Torres_Shimizu_2004}:
\begin{equation}
\label{eq:n_coupled_room_odes}
\dot e_i(t)= -\left(\frac{cA_i}{4V_i} + \frac{c \sum_{\substack{j=1\\ j\neq i}}^N S_{ij}}{4V_i}{} \right)e_i(t) + \sum_{\substack{j=1\\ j\neq i}}^N \frac{cS_{ij}}{4V_i} e_j(t).
\end{equation}
Here, $S_{ij}$ is the area of the aperture between rooms $i$ and $j$.
With reciprocal apertures, $S_{ij}=S_{ji}\geq0$, and $S_{ii}=0$. 
The energy density in each room evolves at a rate that depends linearly on the energy densities in all rooms, including that room itself.


\section{SA energy dynamics and discretisation}
\label{sec:sa_to_markov}
Consider a connected set of rooms, and let  $C_{ij}$ denote the aperture conductance between room $i$ and room $j$, $C_{ij}=C_{ji}=cS_{ij}/4$ $[m^3s^{-1}]$. Room $i$ receives energy from room $j$ at a rate proportional to $C_{ij}e_j$, and sends energy at a rate $C_{ij}e_i$ in the opposite direction. Equation \eqref{eq:n_coupled_room_odes} can therefore be rewritten as,
\begin{equation}
\label{eq:n_coupled_room_odes_alt}
 V_i\dot{e}_i(t) = -\sum_{j \neq i} C_{ij} \left(e_i(t) - e_j(t) \right) - A_ie_i(t).
\end{equation}
We define the symmetric aperture conductance matrix $\mathbf C=[C_{ij}] \in \mathbb{R}_{\geq 0}^{N \times N}$. Let $\mathbf L_{\mathrm C}$ be its Laplacian $\mathbf L_{\mathrm C}=\operatorname{diag}(\mathbf C\mathbf1)-\mathbf C$, $\mathbf D_{\mathrm V}$ be the volume matrix $\mathbf D_{\mathrm V}=\operatorname{diag}(V_1,\ldots,V_N)$, and $\mathbf\Gamma=\operatorname{diag}(\gamma_1,\ldots,\gamma_N)$ with $\gamma_i=cA_i/(4V_i)$. The SA equations in~\eqref{eq:n_coupled_room_odes_alt} can be expressed in the matrix form  as
\begin{equation}
\mathbf D_{\mathrm V}\dot{\mathbf e}
=-(\mathbf L_{\mathrm C}+\mathbf D_{\mathrm V}\mathbf\Gamma)\mathbf e~,
\label{eq:sa_volume_balance}
\end{equation}
where $\mathbf e=[e_1,\ldots,e_N]^\top$ is the vector of room energy-density states. The vector $\mathbf{E}=\mathbf D_{\mathrm V}{\mathbf e}$ describes acoustic energy storage in individual rooms, whereas  $\mathbf L_{\mathrm C}\mathbf e$ describes reciprocal energy  exchange.

From \eqref{eq:sa_volume_balance}, it follows the energy density and room energy ODEs can be written as
\begin{equation}
\dot{\mathbf e}=(\mathbf Q-\mathbf\Gamma)\mathbf e,\qquad
\mathbf Q=-\mathbf D_{\mathrm V}^{-1}\mathbf L_{\mathrm C}~,
\label{eq:sa_les}
\end{equation}
\begin{equation}
\dot{\mathbf E}=(\mathbf Q_{\mathrm E}-\mathbf\Gamma)\mathbf E,  \qquad
\mathbf Q_{\mathrm E}=-\mathbf L_{\mathrm C}\mathbf D_{\mathrm V}^{-1}~,
\label{eq:energy_generator}
\end{equation}
respectively. The system matrices ($\mathbf Q_{\mathrm E}-\mathbf\Gamma$) and ($\mathbf Q_{\mathrm E}-\mathbf\Gamma$) are similar, and therefore share the same set of eigenvalues, $\lambda_k$.
%
%
The solutions of the two sets of ODEs are,
\begin{equation}
\begin{aligned}
\mathbf e(t)&=\exp[(\mathbf Q-\mathbf\Gamma)t]\mathbf e(0),\\
\mathbf E(t)&=\exp[(\mathbf Q_{\mathrm E}-\mathbf\Gamma)t]\mathbf E(0).
\end{aligned}
\label{eq:sa_solution}
\end{equation}
For a finite propagation time $t$, both solution operators have  same eigenvalues, $\exp(\lambda_k t) > 0$.

The following lemma, proven in Appendix~\ref{app:common_slopes}, establishes that in the lossless case only one $\lambda_k=0$, whereas others are negative,  and that if  one of the rooms is absorbing all $\lambda_k<0$.

\begin{lemma}
\label{lemma:sa_symmetry}
In connected rooms, the system matrices 
$\mathbf{Q}-\mathbf\Gamma$  and $\mathbf Q_{\mathrm E}-\mathbf\Gamma$
are negative semidefinite and have the same eigenvalues. In the lossless case, $\mathbf{\Gamma}=\mathbf{0}$, only one eigenvalue is zero,  the  null-space of
$\mathbf Q$  is spanned by
$\mathbf{1}$, and the null-space of and $\mathbf Q_{\mathrm E}$ is spanned by $\mathbf{V}$, the vector of room volumes,  $\mathbf{V}_i=V_i$. In the presence of an absorbing room, $\mathbf{\Gamma}\neq \mathbf{0}$, all eigenvalues  are negative.
\end{lemma}
\noindent

\subsection{Equilibrium}
\label{ssec:lossless_stationary_vector}

At the equilibrium  all energy densities are equal, $e_1(\infty)=\cdots=e_N(\infty)$, and there is no energy exchange through apertures. In the lossless case, $\mathbf{\Gamma}=\mathbf{0}$, from
 (\ref{eq:sa_les}) it follows that at the equilibrium,  $\dot{\mathbf e}(\infty)=\mathbf{0}$, and  $\mathbf{Q}\mathbf{e}(\infty)=\mathbf0$. Lemma \ref{lemma:sa_symmetry} then implies all energy densities are equal, since $\mathbf e(\infty)$ lies in the null-space of $\mathbf Q$, which is spanned by $\mathbf{1}$. Since in the lossless case the total energy is conserved (see Appendix \ref{app:energy_preserve}),  $\sum_iV_ie_i(t)=E_{\mathrm{total}}(0)$, the equilibrium energy density, $e_i(\infty)$,  and energy, $E_i(\infty)$, in room $i$ are 
\begin{equation}
e_i(\infty)=\frac{E_{\mathrm{total}}(0)}{\sum_jV_j},\qquad
E_i(\infty)=E_{\mathrm{total}}(0)\frac{V_i}{\sum_jV_j}.
\label{eq:stationary_dist}
\end{equation}
With absorption, on other hand, it further follows from Lemma \ref{lemma:sa_symmetry} and (\ref{eq:sa_solution}) that all $\lambda_k$ are negative and that all room energies tend to zero.

\subsection{Discretisation}
\label{ssec:discretisation_sa}
At time step $\Delta t$, the lossless density update is
\begin{equation}
\mathbf e((n+1)\Delta t)=\mathbf P\mathbf e(n\Delta t),\qquad
\mathbf P=\exp(\mathbf Q\Delta t).
\label{eq:discrete_markov}
\end{equation}
Appendix~\ref{app:row_stochastic} shows that the propagator matrix $\mathbf P$ is non-negative and row-stochastic, preserving uniform density. Its energy-coordinate counterpart, $\mathbf P_{\mathrm E}=\mathbf D_{\mathrm V}\mathbf P\mathbf D_{\mathrm V}^{-1}$, is column-stochastic and preserves total energy. 

With absorption, the exact update is,
\begin{equation}
\label{eq:unsplit_absorp_update}
\mathbf e \left((n+1) \Delta t \right) = \exp[(\mathbf Q-\mathbf\Gamma)\Delta t] \ \mathbf e(n\Delta t)~,
\end{equation}
which can be approximated as \cite{yazici2010operator}
\begin{equation}
\mathbf e \left((n+1) \Delta t \right) \approx \mathbf P\exp(-\mathbf\Gamma\Delta t) \ \mathbf e(n\Delta t)~. 
\label{eq:discrete_marlov_lossy_decomp}
\end{equation}
This Lie--Trotter approximation has a local one-step error of order $\Delta t^2$, 
\begin{equation}
\exp[(\mathbf Q-\mathbf\Gamma)\Delta t]
=\mathbf P\exp(-\mathbf\Gamma\Delta t)+\mathcal O(\Delta t^2)~,
\end{equation}
and a first-order accumulated error~\cite{yazici2010operator}. The split version of the update will be used in the next section in the development of a GFDN architecture that implements this SA model.


\section{GFDN design from SA energy-transfer rates}
\label{sec:markov_to_gfdn}
Consider a GFDN with $N$ groups with $K$ delay lines per group. Let $\mathbf m_i=(m_{i1},\ldots,m_{iK})^\top\in\mathbb Z_{>0}^{K}$ contain the delay line lengths in samples for group $i$, and let
\begin{equation}
\tau_i=\sum_{k=1}^{K}m_{ik}
\label{eq:group_storage}
\end{equation}
be the group's total delay. Thus, $\tau_i/f_{\mathrm s}$ is the sum of the delay line durations, where $f_{\mathrm s}$ is the audio sampling frequency in Hz, and  the average delay line duration of the group is $\tau_i/(Kf_{\mathrm s})$. 

Figure~\ref{fig:sa-gfdn-overview}(c) shows the proposed GFDN architecture. Note that for the derivations in Sections ~\ref{ssec:new_gfdn_feedback_matrix},~\ref{ssec:energy_balance},~\ref{ssec:coupling_matrix}, we consider the lossless case, since the focus of the paper is on mechanisms of lossless inter-room energy exchange, whereas absorption is accounted for in a standard manner by including attenuation filters in delay lines as elaborated in Section \ref{ssec:absorption}. Thus, the proposed design consists of two  components: choice of the total delays $\tau_i$ to represent room volumes, and the design of the coupling matrix $\tilde{\mathbf\Phi}$ to match the room-energy exchange rates. 

\subsection{Feedback matrix parameterisation}
\label{ssec:new_gfdn_feedback_matrix}

The overall feedback matrix $\tilde{\mathbf A}[n]\in\mathbb R^{NK\times NK}$ of the GFDN architecture in Figure~\ref{fig:sa-gfdn-overview}(c)
is given by
\begin{equation}
\tilde{\mathbf A}[n]=\tilde{\mathbf\Phi}\tilde{\mathbf M}[n]~,
\label{eq:new_block_feedback_matrix}
\end{equation}
where  $\tilde{\mathbf M}[n] \in \mathbb{R}^{NK \times NK}$,
is the block-diagonal matrix of intra-room, possibly time-varying, feedback matrices $\mathbf M_i[n]$,
\begin{equation}
\tilde{\mathbf M}[n]=\operatorname{blkdiag}(\mathbf M_1[n],\ldots,\mathbf M_N[n]),
\label{eq:lifted_matrices_M}
\end{equation}
and $\tilde{\mathbf \Phi} \in \mathbb{R}^{NK \times NK}$ is the lifted version of the inter-room coupling matrix
$\mathbf\Phi \in \mathbb{R}^{N \times N}$,
\begin{equation}
\tilde{\mathbf\Phi}=\mathbf\Phi\otimes\mathbf I_K~.
\label{eq:lifted_matrices_Phi}
\end{equation}
Time-dependent feedback matrices $\mathbf M_i[n]$ and the coupling  $\mathbf \Phi$ matrix are orthogonal to ensure lossless mixing and energy exchange between the rooms, and 
we parameterise the coupling matrix $\mathbf \Phi$ as the exponential of a skew-symmetric matrix,  $\mathbf\Phi=\exp(\mathbf\Theta)$, where 
\begin{equation}
\label{eq:skew_symmetric}
\mathbf{\Theta} = \begin{bmatrix}0 & \theta_{12} & \ldots & \theta_{1N} \\
-\theta_{12} & 0 & \ldots & \theta_{2N} \\
\vdots & \vdots & \ddots & \vdots \\
-\theta_{1N} & -\theta_{2N} & \ldots & 0
\end{bmatrix}.
\end{equation}

The identity lift on the coupling matrix applies the same room coupling to corresponding channel combinations; the intra-group feedback matrices, $\mathbf{M}_i[n]$, mix the channels within each group. More general orthogonal blocks are possible, but their aggregate energy-transfer rates can depend on the directional distribution of port energy. The identity lift keeps the balance derived in Sec.~\ref{ssec:energy_balance} dependent on each group's total outgoing energy.

\subsection{Energy dynamics}
\label{ssec:energy_balance}
In this subsection we establish the condition under which  GFDN energy dynamics matches the energy dynamics of the SA model in   \eqref{eq:energy_generator}, with a focus on the lossless case given by \begin{equation}
\dot{\mathbf E}(t)
=-\mathbf L_{\mathrm C}\mathbf D_{\mathrm V}^{-1}\mathbf E(t)~;
\label{eq:SA_energy_flow}
\end{equation}
the effects of absorption are modelled in a standard manner by means of absorption filters as descibed in Section \ref{ssec:absorption}.
Note that GFDN's feedback junction processes only the samples leaving the delay lines at a given audio step, whereas the SA model describes dynamics of the total energy stored in a room. We relate these quantities through the delay-cell energy as elaborated below.
Let further $\mathbf s_i[n]\in\mathbb R^{\tau_i}$ contain the stored delay-cell samples in group $i$, and $E_i^{\mathrm{FDN}}[n]$ be the expected energy of the $i$ cell,  
\begin{equation}
E_i^{\mathrm{FDN}}[n]=\mathbb E\bigl(\|\mathbf s_i[n]\|_2^2\bigr).
\label{eq:group_energy}
\end{equation}
The expectation is over zero-mean random initial states at fixed internal-matrix realisations. Thus, it is an instantaneous ensemble energy, rather than a time average of a changing decay envelope.

Let $\mathbf T_i\in\mathbb R^{K\times\tau_i}$ select the outgoing cell from each delay line. Define the raw delay-output vector and the internally mixed outgoing vector by
\begin{equation}
\mathbf d_i[n]=\mathbf T_i\mathbf s_i[n]~,\qquad
\mathbf w_i[n]=\mathbf M_i[n]\mathbf d_i[n]~.
\label{eq:port_vectors}
\end{equation}
The incoming vector entering the delay lines is therefore $\mathbf z_i[n]=\sum_j\Phi_{ij}\mathbf w_j[n]$. Because  $\mathbf M_i[n]$ is orthogonal, $\|\mathbf w_i\|^2=\|\mathbf d_i\|^2$. Once the excitation has stopped, each time step removes the outgoing cells from delay line $i$, appends the incoming cells, and shifts the remaining cells along. The change in the energy of the line is therefore the incoming energy minus the outgoing energy:
\begin{equation}
\|\mathbf s_i[n+1]\|_2^2-\|\mathbf s_i[n]\|_2^2
=\|\mathbf z_i[n]\|_2^2-\|\mathbf w_i[n]\|_2^2.
\label{eq:FDN_energy_balance}
\end{equation}
Note that  we consider the source-free condition, since the statistical acoustics (SA) model that we aim implement pertains to acoustic energy dynamics after the source has stopped, so the derivation holds only in this regime.

We define the outgoing port energy $W_i[n]=\mathbb E(\|\mathbf w_i[n]\|_2^2)$ and the increment $\Delta E_i^{\mathrm{FDN}}[n]=E_i^{\mathrm{FDN}}[n+1]-E_i^{\mathrm{FDN}}[n]$, which satisfy the following relationship:
\begin{equation}
\begin{aligned}
\Delta E_i^{\mathrm{FDN}}[n]&=\sum_j\Phi_{ij}^2W_j[n]-W_i[n]+R_i[n],\\
R_i[n]&=\sum_{j\ne k}\Phi_{ij}\Phi_{ik}\mathbb E\bigl(\mathbf w_j[n]^\top\mathbf w_k[n]\bigr).
\end{aligned}
\label{eq:FDN_expected_energy}
\end{equation}
The residual $R_i[n]$ contains inter-group cross terms (i.e.~cross-talk between individual FDNs). It vanishes when $\mathbb E(\mathbf w_j^\top\mathbf w_k)=0$ for every $j\ne k$.

To relate port energy to total stored energy, we define the $i$th group's energy density per delay-cell, $e_i^{\mathrm{FDN}}[n]$, and assume approximately uniform delay-cell second moments within each group:
\begin{equation}
\begin{aligned}
e_i^{\mathrm{FDN}}[n]&:=\frac{E_i^{\mathrm{FDN}}[n]}{\tau_i},\\
\mathbb E(s_{i,k}^2[n])&\approx e_i^{\mathrm{FDN}}[n],\quad k=1,\ldots,\tau_i.
\end{aligned}
\label{eq:local_uniformity}
\end{equation}
This density is energy per delay-cell, whereas the SA density is energy per physical volume units. There are $\tau_i$ stored cells and $K$ outgoing cells, hence
\begin{equation}
W_i[n]\approx K e_i^{\mathrm{FDN}}[n]=\frac{K}{\tau_i}E_i^{\mathrm{FDN}}[n].
\label{eq:FDN_incident_energy}
\end{equation}
This relation is exact under exactly uniform local second moments in \eqref{eq:local_uniformity}. The separate assumption, $R_i[n]\approx0$, concerns inter-group delay-cell state correlations and does not follow from local uniformity. Together, these assumptions lead to the  energy dynamics relationship established next.

Let $\mathbf E^{\mathrm{FDN}}$ be the vector  of  the group energies, let $\mathbf D_\tau=\operatorname{diag}(\tau_1,\ldots,\tau_N)$ and define $\mathbf e^{\mathrm{FDN}}=\mathbf D_\tau^{-1}\mathbf E^{\mathrm{FDN}}$, the energy per delay sample.
The common sample index $n$ is omitted for brevity. Inserting these definitions into~\eqref{eq:FDN_expected_energy} gives the per-sample energy increment, $\Delta\mathbf E^{\mathrm{FDN}}
\approx-K(\mathbf I-\mathbf\Phi^{\odot2})\mathbf e^{\mathrm{FDN}}$, 
where $(.)^{\odot 2}$ is the element-wise square operation. Expressed in terms of the group energies, this gives the equation which governs GFDN energy dynamics:
\begin{equation}
\Delta\mathbf E^{\mathrm{FDN}} \approx K(\mathbf\Phi^{\odot2}-\mathbf I)\mathbf D_\tau^{-1}\mathbf E^{\mathrm{FDN}}~.
\label{eq:FDN_energy_rate}
\end{equation}
As in the SA balance~\eqref{eq:SA_energy_flow}, energy exchange is governed by an exchange operator acting on a density vector. Multiplying both sides by $f_{\mathrm s}$ converts the increment to an energy rate.
The relation between GFDN delay-cell and SA physical-volume energy densities is established by the following theorem.
\begin{theorem}
\label{thm:volume_delay_ratio}
In the lossless case, exact matching of the energy system matrix of the SA model in (\ref{eq:energy_generator}), by the GFDN's energy system matrix in (\ref{eq:FDN_energy_rate}) requires
\begin{equation}
\boldsymbol\tau=\frac{\mathbf V}{v},\qquad v>0,
\label{eq:volume_delay_ratio}
\end{equation}
where $\boldsymbol\tau=(\tau_1,\ldots,\tau_N)^\top$ and $\mathbf V=(V_1,\ldots,V_N)^\top$.
\end{theorem}
\begin{proof}
With $\mathbf E^{\mathrm{FDN}}=\boldsymbol\tau$, \eqref{eq:FDN_energy_rate} becomes,
\begin{equation*}
\begin{aligned}
\Delta \mathbf E_\mathrm{FDN} &= K(\mathbf \Phi^{\odot 2} - \mathbf I) \mathbf{1}, \\
&= K (\mathbf \Phi^{\odot 2}\mathbf 1 - \mathbf 1)  = \mathbf 0 \quad \because \mathbf \Phi^{\odot 2} \mathbf 1 = \mathbf 1.
\end{aligned}
\end{equation*}
Orthogonality makes $\mathbf\Phi^{\odot2}$ doubly stochastic, so the increment in~\eqref{eq:FDN_energy_rate} vanishes, i.e, $\Delta \mathbf E^\mathrm{FDN} = \mathbf{0}$ at $\mathbf E^{\mathrm{FDN}}=\boldsymbol\tau$. Therefore, $\bm \tau$ constitutes the null-space of the GFDN's system matrix. The SA system matrix in~\eqref{eq:energy_generator} has a one-dimensional null-space spanned by $\mathbf V$. If the system matrices are equal, $\boldsymbol\tau$ must therefore be proportional to $\mathbf V$.
\end{proof}

{\sl Remark.}
The common ratio $v=V_i/\tau_i$ is the physical volume represented by one delay-cell. Consequently, $e_i^{\mathrm{FDN}}/v=E_i^{\mathrm{FDN}}/V_i$ is the corresponding energy density per physical volume. With GFDN's delay-cell energy proportionate to the energy  of the corresponding volume in the underlying SA model, the GFDN's energy model retains the SA model's stationary energy distribution vector, $\mathbf{V}$, defined in Sec.~\ref{ssec:lossless_stationary_vector} even when the coupling rates do not match exactly. However, this condition does not guarantee convergence of every pressure-domain realisation. In the next subsection we propose design which guarantees this convergence.

\subsection{Coupling matrix design}
\label{ssec:coupling_matrix}
With $\mathbf D_\tau^{-1}=v\mathbf D_{\mathrm V}^{-1}$, we define the effective {\sl volume flow rate} through the GFDN's feedback matrix,
\begin{equation}
H=f_{\mathrm s}Kv.
\label{eq:junction_volume_flow}
\end{equation}
and the GFDN's energy exchange Laplacian,
\begin{equation}
\mathbf L_{\mathrm{GFDN}}=H(\mathbf I-\mathbf\Phi^{\odot2})~,
\label{eq:gfdn_exchange_laplacian}
\end{equation}
in the same units as $\mathbf L_{\mathrm C}$. It can be verified that owing to the orthogonality of $\mathbf\Phi$,
rows and columns of $\mathbf L_{\mathrm{GFDN}}$ sum to zero. 
The energy dynamics of the underlying continuous time system therefore obeys
\begin{equation}
f_{\mathrm s}\Delta\mathbf  E^{\mathrm{FDN}}
\approx \mathbf Q_{\mathrm{E,GFDN}} \mathbf E^{\mathrm{FDN}}~,
\label{eq:FDN_matched_flow}
\end{equation}
where $\mathbf Q_{\mathrm{E,GFDN}}$ is the  system matrix
\begin{equation}
\label{eq:gfdn_energy_generator}
\mathbf Q_{\mathrm{E,GFDN}}
=-\mathbf L_{\mathrm{GFDN}}\mathbf D_{\mathrm V}^{-1}
=f_{\mathrm s}K(\mathbf\Phi^{\odot2}-\mathbf I)\mathbf D_\tau^{-1}.
\end{equation}
%
Comparing~\eqref{eq:FDN_matched_flow} with the SA energy dynamics  in~\eqref{eq:SA_energy_flow}, the GFDN will match the SA energy dynamics with  $\mathbf L_{\mathrm{GFDN}}=\mathbf L_{\mathrm C}$. The  needed GFDN junction scattering matrix therefore needs to satisfy
\begin{equation}
\mathbf\Phi^{\odot2}=  \mathbf I-\frac{\mathbf L_{\mathrm C}}{H}.
\label{eq:target_junction_weights}
\end{equation}
Its off-diagonal entries are given by the coupling coefficients,
\begin{equation}\Phi_{ij}^2=\frac{C_{ij}}{H}=\frac{cS_{ij}}{4H},\qquad i\ne j.
\label{eq:coupling_design}
\end{equation}
Orthogonality of $\mathbf\Phi$ then gives the squared diagonal entries as $\Phi_{ii}^2=1-\sum_{j\ne i}\Phi_{ij}^2$. The target $\mathbf\Phi^{\odot2}$ is symmetric and doubly stochastic (row-stochastic and column-stochastic), and non-negative if $H$ is set so that  $H\geq\max_i\sum_{j\ne i}C_{ij}$.

Constructing $\mathbf\Phi^{\odot2}$ further requires  its entries  be element-wise squares of a real orthogonal matrix. For a three-room chain, zero coupling between the first and last rooms would make the first and third rows of $\mathbf\Phi$ overlap only in their middle entries, so they cannot be orthonormal with both adjacent apertures open. Thus, this construction cannot generally match every aperture conductance matrix exactly. 

We propose the following design:

\subsubsection{Volume flow rate $H$}
For aperture control, we choose one $H$ for the largest intended aperture area and keep the storage scale, $v$, fixed while updating the coupling rates. Larger $H$ reduces the junction fractions and construction error, while shortening the delays at fixed $K$, $f_{\mathrm s}$ and room volumes. This numerical condition is distinct from the physical small-aperture condition that keeps each room approximately diffuse.

\subsubsection{Coupling matrix $\mathbf\Phi$}
\noindent \paragraph{$N=2$}: For two rooms, we choose,
\begin{equation}
\mathbf\Phi=\begin{bmatrix}\cos\theta&\sin\theta\\-\sin\theta&\cos\theta\end{bmatrix},
\end{equation}
which gives the direct rule,
\begin{equation}
\theta=\arcsin\sqrt{\frac{C_{12}}H},\qquad 0\leq C_{12}/H\leq1.
\label{eq:coupling_angle_exact}
\end{equation}
This exactly matches the two-room conductances of the closed energy model. 
\noindent \paragraph{$N > 2$}: For more than two rooms, we choose,
\begin{equation}
\theta_{ij}=\arcsin\sqrt{\frac{C_{ij}}H}
\approx\sqrt{\frac{C_{ij}}H},\qquad i<j,
\label{eq:coupling_angle_approx}
\end{equation}
and form $\mathbf\Phi=\exp(\mathbf\Theta)$. The small-angle approximation holds for small aperture areas. Each isolated room pair is rate matched, but the combined exponential changes the multi-room coupling coefficients. The squared entries can become non-reciprocal and can introduce coupling where no aperture is present. 

\subsection{Absorption}
\label{ssec:absorption}
For frequency-independent absorption, the rate $\gamma_i$ in~\eqref{eq:sa_les} gives the per-traversal amplitude gain,
\begin{equation}
g_{ik}=\exp\!\left(-\frac{\gamma_i m_{ik}}{2f_{\mathrm s}}\right),\qquad
\mathbf G_i=\operatorname{diag}(g_{i1},\ldots,g_{iK}).
\label{eq:traversal_absorption}
\end{equation}
With $\tilde{\mathbf G}=\operatorname{blkdiag}(\mathbf G_1,\ldots,\mathbf G_N)$, the full lossy feedback matrix is,
\begin{equation}
\tilde{\mathbf A}[n]=\tilde{\mathbf\Phi}\tilde{\mathbf M}[n]\tilde{\mathbf G}.
\label{eq:lossy_feedback}
\end{equation}
The lossless case has $\tilde{\mathbf G}=\mathbf I$. With absorption, the outgoing vector becomes $\mathbf w_{\mathrm a,i}[n]=\mathbf M_i[n]\mathbf G_i\mathbf d_i[n]$ and the incoming vector is $\mathbf z_i[n]=\sum_j\Phi_{ij}\mathbf w_{\mathrm a,j}[n]$.

For a prescribed frequency-dependent decay time $T_{60,i}(\omega)$, the conventional delay line filter response is,
\begin{equation}
20\log_{10}|g_{ik}(e^{\mathrm j\omega})|
=-\frac{60m_{ik}}{f_{\mathrm s}T_{60,i}(\omega)}.
\end{equation}
The examples in Sec.~\ref{sec:eval} use frequency-independent gains.

A completed traversal along a delay line has the same gain as distributing $\exp[-\gamma_i/(2f_{\mathrm s})]$ over its $m_{ik}$ delay-cells, provided the output is read after attenuation. However, the delay-cell energies differ during a traversal. Our energy tracking procedure reconstructs the delay-cell samples from the raw output vector $\mathbf d_i[n]$ before applying the lumped gain. An initially noise-filled delay line contains samples that will reach its output at different times. Therefore, our model retains traversal losses, i.e, the lumped attenuation contribution to one time-update differs from the absorption predicted by SA.

In general, the energy trajectory of the pressure-domain GFDN is not guaranteed to match the trajectory predicted by the GFDN's  energy model. The sources of error due to lumped attenuation, local uniformity failure, and presence of cross-correlation terms are explained in Appendix~\ref{app:closure_error}.


\subsection{Time-varying intra-group mixing}
\label{ssec:steady_state_fdn}

We allow the intra-group feedback matrices to vary \cite{Schlecht_Habets_2015} while keeping the coupling matrix fixed in order to improve the validity of the approximation $R_i[n]\approx 0$.
A general norm-preserving modulation is
\begin{equation}
\mathbf M_i[n]=\exp(\mathbf K_i[n])\mathbf M_i^{(0)},\qquad
\mathbf K_i[n]^\top=-\mathbf K_i[n],
\label{eq:time_varying_feedback}
\end{equation}
where $\mathbf M_i^{(0)}$ is a fixed orthogonal base matrix and $\mathbf K_i[n]$ is a prescribed smoothly varying skew-symmetric matrix. The matrices remain orthonormal at every step. 
For even $K$, we set,
\begin{equation}
\begin{aligned}
\mathbf K_i[n]&=\operatorname{blkdiag}\bigl(\xi_{i,1}[n]\mathbf J,\ldots,\xi_{i,K/2}[n]\mathbf J\bigr),\\
\mathbf J&=\begin{bmatrix}0&-1\\1&0\end{bmatrix}.
\end{aligned}
\end{equation}
Exponentiation produces independent planar rotations. Their angles are,
\begin{equation}
\xi_{i,\ell}[n]=a_{i,\ell}\sin(2\pi f_{i,\ell}n/f_{\mathrm s}+\varphi_{i,\ell}).
\end{equation}
At initialisation, phases are drawn from $\mathcal U(0,2\pi)$, frequencies from $\mathcal U(f_0(1-s),f_0(1+s))$, and amplitudes from $\mathcal U(a_0(1-s),a_0(1+s))$. These phases and amplitudes are then held fixed, giving a deterministic time-varying matrix. The nominal frequency, amplitude and relative spread are $f_0$, $a_0$ and $s$.

Orthonormal modulation preserves stored energy, but does not guarantee the room-energy dynamics in (\ref{eq:FDN_matched_flow}). Instead, it is used to minimise the cross-terms in \eqref{eq:FDN_expected_energy}. 
The isotropic full-state second moment used to check equilibrium consistency in \eqref{eq:local_uniformity}, is invariant, and described briefly in Appendix~\ref{app:fdn_steady_state_energy}. However, orthogonality itself does not preserve zero cross-correlations for non-isotropic second-moment states. Local uniformity guarantees isotropic second moment states within one group, but not among groups.

Therefore, uncorrelated but non-uniform delay-cell states among groups can develop inter-group correlations under orthogonal mixing. Consequently, the inter-group cross terms $R_i[n]$ in~\eqref{eq:FDN_expected_energy} need not vanish, even if the groups are initially uncorrelated. 
Time-varying feedback disrupts persistent coherent correlations and promotes statistical mixing, which keeps $R_i[n]$ close to zero.

\subsection{Implementation}

The algorithm for the GFDN initialisation and real-time update is given in Algorithm~\ref{alg:gfdn-design}. Note that the geometry and source-receiver room updates run in an asynchronous thread at a much slower rate than the audio sampling rate.


\begin{algorithm}[t]
\caption{Geometry-based GFDN design and real-time update}
\label{alg:gfdn-design}
\begin{algorithmic}[1]
\Require Room volumes \(V_i\), reciprocal aperture areas \(S_{ij}\),
absorptive areas \(A_i\), sound speed \(c\), sample rate \(f_s\),
\(K\) delay lines per room, input signal $x(n)$.
\Require Upper bounds \(C_{ij}^{\max}\) on aperture conductance,
\Statex \textbf{Initialise the GFDN}:
\State Choose a common volume per delay cell \(v>0\) such that
\Statex 
  $H=f_sKv \ge C_{ij}^{\mathrm{max}}$.
  \For {each group $i = 1, \ldots, N$}
\State Allocate integer delays \(m_{ik}\ge 1\) with
\Statex \hspace{\algorithmicindent} \(\tau_i=\sum_{k=1}^{K}m_{ik}=V_i/v\).
\State Choose an orthogonal intra-group \(\mathbf M_i^{(0)}\) for each room.
\EndFor

\Ensure Output signal $y(n)$
\Statex \textbf{Async. geometry update: $S_{ij}, A_i$}

  \State \(C_{ij}\gets cS_{ij}/4\) for \(i\ne j\)
  \State \(\Theta_{ij}\gets\arcsin\sqrt{C_{ij}/H}\) for \(i<j\)
  \State Set \(\Theta_{ji}=- \Theta_{ij}\) and \( \Theta_{ii}=0\).
   \State \(\gamma_i\gets cA_i/(4V_i)\)
  \State \(\mathbf G_i\gets\operatorname{diag}
    \bigl(\exp[-\frac{\gamma_i \mathbf m_{i}}{2f_s}]\bigr)\)
 \State \(\mathbf \Phi\gets\exp(\mathbf \Theta)\)

\Statex \textbf{Async. source-receiver position update}: source room $s \in \{1,\ldots,N\}$, receiver room, $r \in \{1,\ldots,N\}$
\State  $\mathbf b_s \gets \frac{1}{\sqrt K} \mathbf 1_K$, $\mathbf b_i \gets \mathbf 0_K, \quad i\neq s$. 
\State  $\mathbf c_r \gets \frac{1}{\sqrt K} \mathbf 1_K$, $\mathbf c_i \gets \mathbf 0_K, \quad i \neq r$.

\Statex \textbf{Time domain processing at audio rate $f_s$}:
\For{each audio sample \(n\)}
   \State Output signal $y(n) \gets 0$.
   \For {each group $i = 1,\ldots, N$}
  \State Read the delay line outputs \(\mathbf d_i[n]\).
  \State Form the orthogonal mixer \(\mathbf M_i[n]\) using (36)--(38).
  \State \(\mathbf w_{\mathrm a,i}[n]\gets \mathbf M_i[n] \mathbf G_i\mathbf d_i[n].\)
  \State \(\mathbf z_i[n]\gets\sum_j  \Phi_{ij}\mathbf w_{\mathrm a,j}[n].\)
  \State Write \(\mathbf z_i[n] +\mathbf b_i x[n] \)\ to the delay lines of group $i$. 
  \State $y(n) \gets  y(n) +  \mathbf c_i^\top\mathbf w_{\mathrm{a},i}[n]$.
  \EndFor
\EndFor

\end{algorithmic}
\end{algorithm}

\begin{figure*}[!t]
\centering
\includegraphics[width=.86\textwidth]{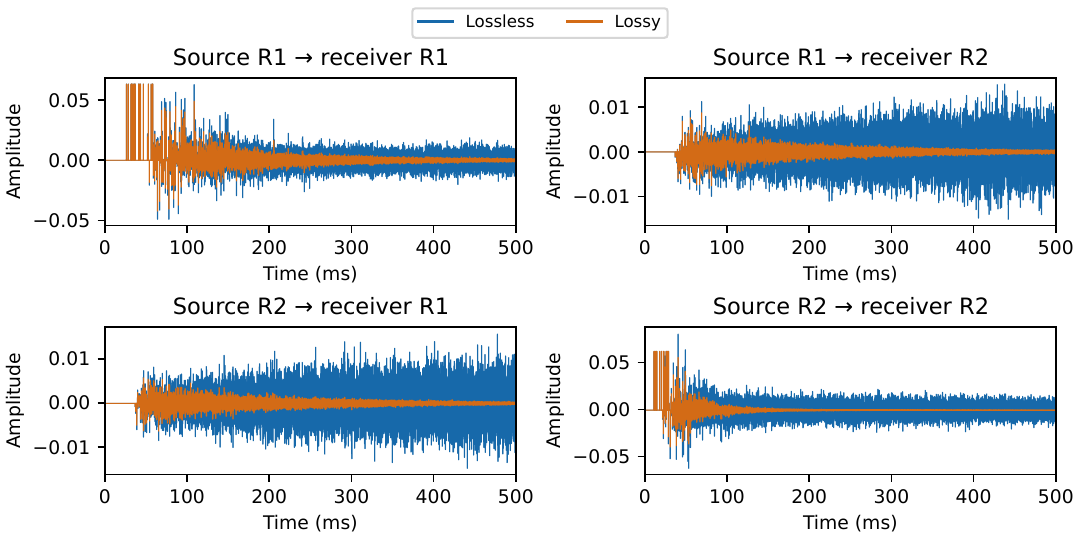}
\caption{Two-room impulse responses with time-varying intra-group feedback and unit-norm group input and receiver weights. Rows select the source room and columns the receiver room; both lossless and lossy responses are shown.}
\label{fig:2room_gfdK_ir}
\end{figure*}

\begin{figure*}[!t]
\centering
\includegraphics[width=.86\textwidth]{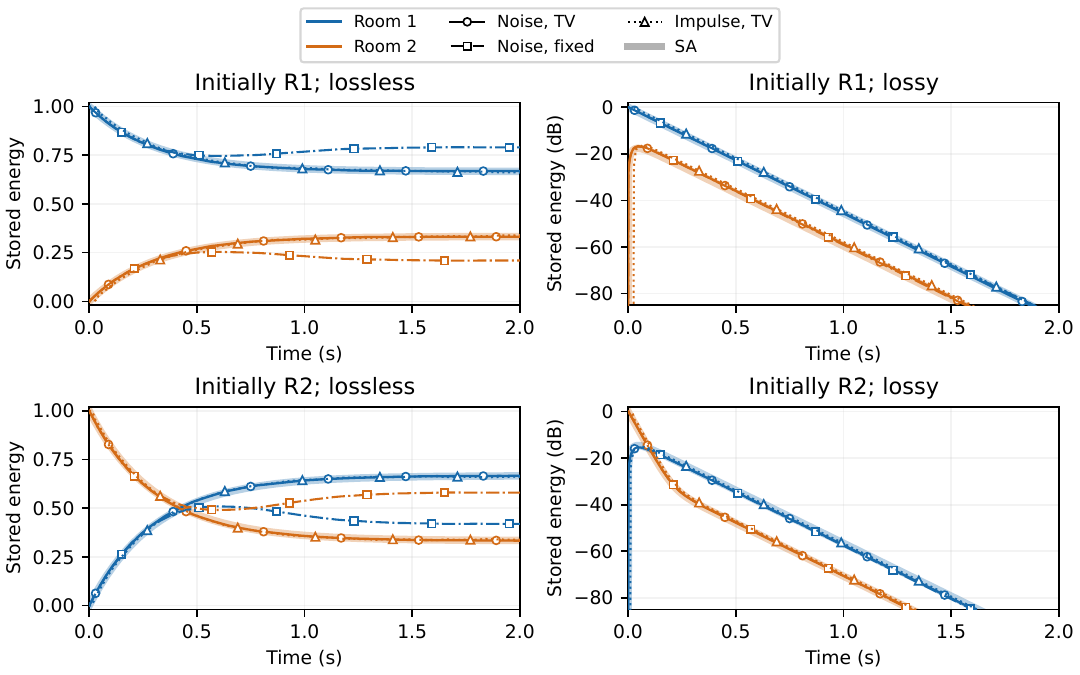}
\caption{Two-room stored-energy trajectories over the first two seconds. Rows initialize R1 and R2 respectively; left: lossless, right: lossy. Colours identify the observed room. The line styles compare SA, the means of 16 noise starts with time-varying (TV) or fixed feedback, and one unit-energy impulse start with TV feedback. Broad translucent curves show SA; circles, squares and triangles distinguish TV feedback matrix with noise start, fixed feedback matrix with noise start and TV feedback matrix with impulse start curves, with marker times staggered across methods and rooms. Shading on lossless TV feedback matrix with noise start curves shows one standard error, over 16 realisations. All curves use unit source energy, and the numerical error windows extend beyond the displayed interval when applicable.}
\label{fig:2room_energy}
\end{figure*}

\begin{figure*}[!t]
\centering
\includegraphics[width=.86\textwidth]{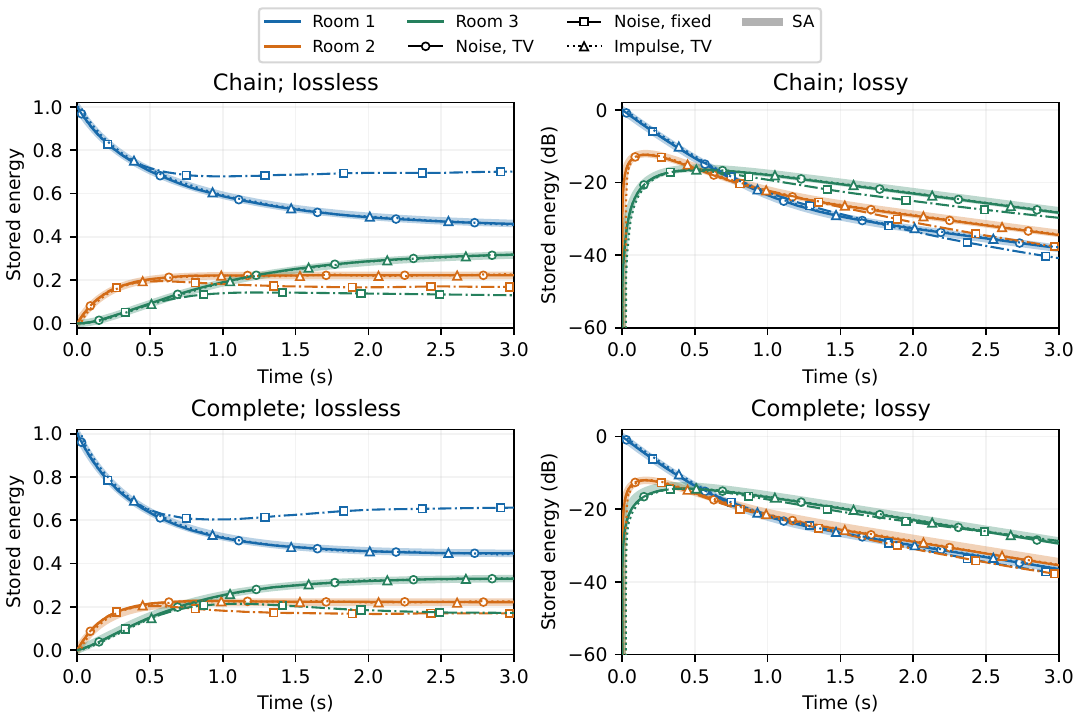}
\caption{Three-room stored-energy trajectories over the first three seconds, with initial unit energy in R1. Top: chain topology, with only R1--R2 ($S_{12}=2$~m$^2$) and R2--R3 ($S_{23}=1.5$~m$^2$) connected. Bottom: complete topology, which additionally connects R1--R3 ($S_{13}=0.5$~m$^2$). Left: lossless; right: lossy with $\alpha=(0.06,0.02,0.005)$. Colours identify the observed room. Broad translucent curves show SA; circles, squares and triangles distinguish TV feedback matrix with noise start, fixed feedback matrix with noise start and TV feedback matrix with impulse start curves, with marker times staggered across methods and rooms. Noise start curves average 16 starts; lossless TV feedback matrix with noise start shading shows one standard error. Error metrics use the full valid record.}
\label{fig:3room_energy}
\end{figure*}

\begin{figure*}[!t]
\centering
\includegraphics[width=.92\textwidth]{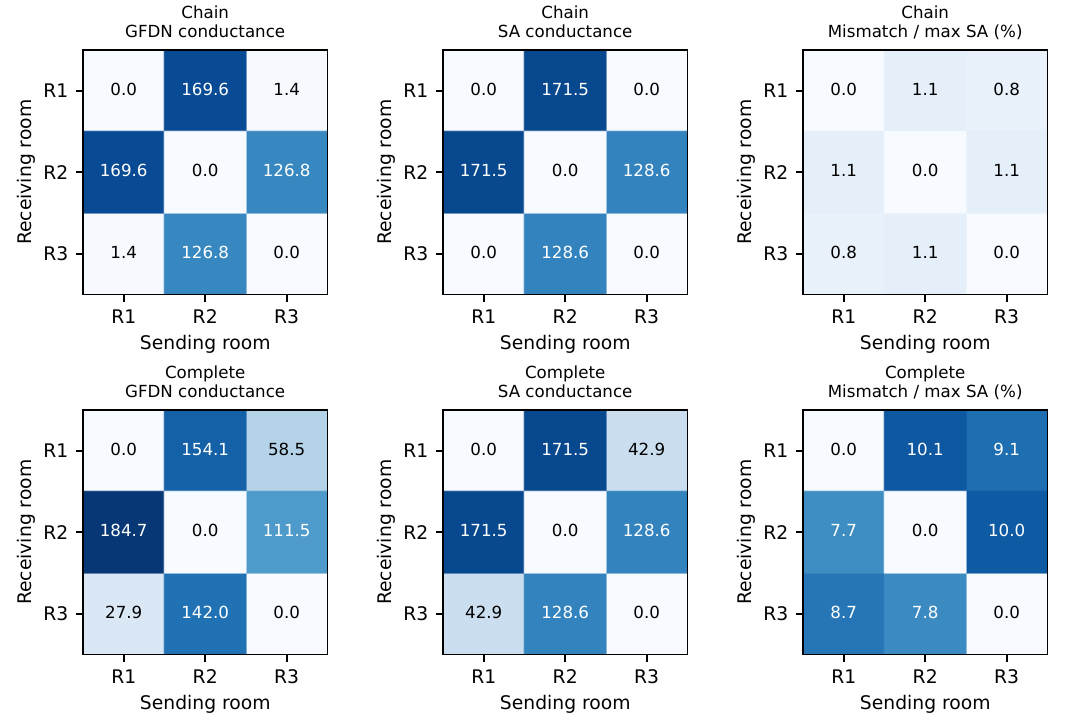}
\caption{Actual GFDN conductances $H\Phi_{ij}^2$ ($\mathbf L_\mathrm{GFDN}$ in matrix form), SA conductances $cS_{ij}/4$ ($\mathbf L_\mathrm C$ in matrix form) and absolute mismatch normalized by the largest SA aperture conductance. Matrix rows receive energy and columns send it; diagonal entries are excluded. The full multi-room exponential is an approximate rate realization.}
\label{fig:3room_coupling_match}
\end{figure*}

\section{Numerical Examples}
\label{sec:eval}

In this section we evaluate how closely the proposed GFDN architecture design emulates SA room-energy trajectories. The implementation uses pyFDN version 0.7.0~\cite{Schlecht2026pyFDN}, with the paper-specific experiments available in the SA2GFDN repository~\cite{SA2GFDN2026Code}. Listening examples are available at \url{https://ccrma.stanford.edu/~orchi/FDN/GFDN/SA2GFDN/listening}. 

The speed of sound is $c=343$~m/s and $f_{\mathrm s}=48$~kHz. All groups use $K=16$ lines unless stated otherwise. Integer delay lengths are apportioned to make their group totals exactly proportional to room volumes; coprimality is not imposed after this adjustment. 


\subsection{Diffuse initial conditions}
\label{ssec:diffuse_start}
The primary comparison uses a source-free decay from an initially diffuse state in one room. Recall that each group in the GFDN models the energy state in one room. We draw independent standard Gaussian samples in  delay-cells of the group corresponding to the considered room, set  initial states of all other groups to zero, and normalise the selected group to unit total energy. The resulting state is uniform on the unit sphere and has zero mean and covariance $\mathbf I_{\tau_i}/\tau_i$. Normalisation removes realisation-to-realisation energy fluctuations. As a result, the delay-cell samples are no longer independent Gaussian variables, but retain the isotropic second moment needed by the derivation. We average $16$ independent noise initialisations for both fixed feedback and time-varying configurations.

The reference uses the initial energy state $\mathbf E(0)=\mathbf u_s$, where $\mathbf u_s$ is the $s$th canonical unit vector for $s=0,\ldots,N-1$, where $N$ is the number of groups, so $\mathbf e(0)=\mathbf D_{\mathrm V}^{-1}\mathbf u_s$. The GFDN records every raw delay-output vector $\mathbf d_i[n]$ defined in~\eqref{eq:port_vectors}, without output filtering. Their $k$th components give the reconstructed pre-update stored energy for the $i$th group in the GFDN directly:
\begin{equation}
\hat E_i[n]=\sum_{k=1}^{K}\sum_{r=0}^{m_{ik}-1}d_{i,k}[n+r]^2.
\label{eq:measured_ledger}
\end{equation}
Each forward window contains the delay-cell states stored in that delay line. Averaging $\hat E_i[n]$ over the initial states gives the ensemble trajectory $\bar E_i^{\rm FDN}[n]$.

For each case we report the mean absolute error (MAE) of the ensemble-mean energy, 
\begin{equation}
\label{eq:mae}
\delta_\mathrm{MAE} = 100 \operatorname{mean}_{n,i}|\bar E_i^{\rm FDN}[n]-E_i^{\rm SA}[n]|,
\end{equation}
in percentage points of initial energy. We retain the onset in the displayed trajectories and separate errors over $0-200$~ms and the subsequent interval. For lossy cases, the numerical error average stops when reference total energy has fallen by $-60$~dB, or at the render end. Each render lasts $5$ seconds. 
The two-room and three-room figures display the first two and three seconds, respectively. The energy-error metrics use the complete valid evaluation window. For the three-room lossy examples, we also measure mean absolute log-energy error over $0.2-3$~s, retaining only reference room energies above $-60$~dB relative to initial energy. Lossless SA relaxation times are calculated from its nonzero system matrix eigenvalues.

The intra-group rotations use nominal frequency $f_0=1$~Hz, amplitude $a_0=3$~rad and spread $s=0.3$, whereas the coupling matrix is time-invariant. 
GFDN simulations
use unit-norm input and output gains over each group. Both Fig.~\ref{fig:2room_energy} and Fig.~\ref{fig:3room_energy} compare noise initialisation with fixed or time-varying feedback matrix, and an impulse initialisation with time-varying feedback matrix against the same SA reference. Coupling and loss parameters follow from geometry, absorption and storage --- no trajectory fitting is performed.

\subsection{Two rooms}
\label{ssec:eval_2rooms}
The volumes of considered rooms are $160$ and $80$~m$^3$, and they are connected by a $2$~m$^2$ aperture. For the absorption example, $\alpha=(0.1,0.3)$ and $A_i=6V_i^{2/3}\alpha_i$. These cube-equivalent surface areas specify the absorption parameterisation, rather than a detailed wall-and-aperture geometry. The sum of the the delays across 16 lines is $31\,198$ samples for the group corresponding to the larger room  and $15\,599$ samples for the group corresponding to the smaller room. 
The lossless SA model has one non-zero relaxation time of $0.311$~s. 

Figures~\ref{fig:2room_gfdK_ir} and~\ref{fig:2room_energy} show the impulse responses and energy comparisons. 
Across all four two-room cases, time-varying feedback with noise initialisations gives $\delta_\mathrm{MAE}$ of $0.080–0.178$\% of initial energy, with peak error below $5.561\%$. Early and late $\delta_\mathrm{MAE}$s are below $0.622\%$ and $0.167\%$, respectively. Impulse initialisations produce larger onset errors, reaching $5.154\%$ over the first $200$ ms.

Fixed-feedback matrix with noise initialisations develop a lossless energy-level bias, whereas the time-varying (TV) feedback matrix with noise initialisations and impulse initialisation follow the SA exchange more closely after onset. The lossy trajectories are less sensitive to the feedback choice.

\subsection{Three rooms}
The volumes of simulated rooms are $(160,80,120)$~m$^3$, with $S_{12}=2$~m$^2$ and $S_{23}=1.5$~m$^2$. We consider the chain topology with $S_{13}=0$ and  the complete topology with $S_{13}=0.5$~m$^2$. Total group delays are  $(\tau_1, \tau_2, \tau_3) = (30\,780,15\,390,23\,085)$ samples. Both topologies use the same delays and internal matrices, with initial energy in Room 1 (R1).

For the lossy comparison, we choose $\alpha=(0.06,0.02,0.005)$ with the same cube-equivalent areas as above. The corresponding energy-loss rates are approximately $(\gamma_1, \gamma_2, \gamma_3) = (5.686,2.388,0.522)$~s$^{-1}$. The weakly absorbing third FDN retains energy and feeds it back into the more strongly absorbing FDNs, exposing a transition from rapid initial decay to a slower tail. This example was selected from the SA trajectories to make the coupled decay visible. 

Figure~\ref{fig:3room_energy} shows accurate agreement with SA in both topologies for the TV feedback configuration. Across the all four three-room cases (lossy, lossless, chained and complete), full-window $\delta_{\mathrm{MAE}}$ is $0.046\%-0.220\%$ of initial energy, with peak error below $1.523$\%. Early and late $\delta_{\mathrm{MAE}}$s are below $0.603$\% and $0.205$\%, respectively. For the two lossy cases, post-onset log-energy $\delta_{\mathrm{MAE}}$ is below $0.50$~dB. Impulse initialisations produce larger onset errors, reaching $3.05$\% $\delta_{\mathrm{MAE}}$ over the first $200$~ms. 

\subsection{Feedback robustness}
\label{ssec:tv_matrix}
To test whether the improvement held across several initialisations of intra-group feedback matrices, $\mathbf M_i^{(0)}$, we used $5$ independently drawn intra-group feedback matrices and excited each of the three rooms in turn. For each matrix and source room, we tested fixed feedback and TV feedback with two independent seeds. We averaged the energy trajectories from $8$ noise starts per case before computing $\delta_{\mathrm{MAE}}$ against the SA reference. Across both topologies, $\delta_{\mathrm{MAE}}$ ranged from $10.641$\% to $15.591$\% of initial energy with fixed feedback and from $0.113$\% to $0.423$\% with time-varying modulation. Every time-varying case had a lower $\delta_{\mathrm{MAE}}$ than every fixed-feedback case.

\subsection{Coupling-design error}
\label{ssec:error_attribution}

 The difference between the GFDN's energy exchange Laplacian, $\mathbf L_\mathrm{GFDN}$, and the SA model's Laplacian, $\mathbf L_\mathrm{C}$, isolates the aperture conductance construction error. Figure~\ref{fig:3room_coupling_match} reports the two Laplacians showing the conductances and their difference for both topologies. Maximum entry mismatch, normalised by the largest desired conductance, is $1.086$\% for the chain and $10.149$\% for the complete topology. 
We compare nonzero eigenvalues of the SA system  matrix and the matched  GFDN's system matrix for the two topologies . In particular, we
compare $\mathbf Q_{\mathrm{E,GFDN}}-\mathbf\Gamma$ with $\mathbf Q_{\mathrm E}-\mathbf\Gamma$, and 
set $\mathbf\Gamma = \mathbf{0}$ in the lossless case.  The largest relative difference, measured with respect to the magnitude of the matched SA eigenvalue, is $1.70$\% and occurs in the lossless complete topology.

Since eigenvalues alone do not determine the room-energy trajectories, we initialise each room in turn with unit energy and propagate both models from the same initial condition. Then we calculate the MAE between their trajectories, $\epsilon_\mathrm{MAE}$.
\begin{equation}
\begin{aligned}
\mathbf E_{\mathrm{GFDN}}(t_m)  &= \exp \left[(\mathbf Q_{\mathrm{E,GFDN}}-\mathbf\Gamma)t_m\right]\mathbf E(0),\\
\mathbf E_{\mathrm{SA}}(t_m) &= \exp \left[(\mathbf Q_{\mathrm E}-\mathbf\Gamma)t_m\right] \mathbf E(0),\\
\epsilon_\mathrm{MAE}
  &= \frac{100}{NM }
     \sum_{m=0}^{M-1}
     \frac{\left\|\mathbf E_{\mathrm{SA}}(t_m)
            -\mathbf E_{\mathrm{GFDN}}(t_m)\right\|_1}{\left\| \mathbf E(0) \right\|_1} .
\end{aligned}
\end{equation}
Here, $N$ is the number of rooms, $\left\|\mathbf E(0)\right\|_1=1$ is the initial total stored energy. The trajectory sampling rate is $1$~kHz; therefore, $t_m=m\,\mathrm{ms}$ with $M=3001$ over $0-3$~s. 

Across both topologies, both loss settings, and all three source rooms, the largest $\epsilon_\mathrm{MAE}$ is below $0.537$\% of initial energy, and the largest absolute error at any room and time (peak error) is below $2.402$\%. These comparisons quantify coupling-design
error between the two energy models.

We then assess the accuracy of the source-free system in a dynamic setting where aperture R2--R3 closes linearly over $1.0-1.25$~s and reopens linearly over $2.0-2.25$~s, whereas $H$, delays and other apertures do not change. Across all source rooms, both topologies and loss settings, $\epsilon_\mathrm{MAE}$ over $0-3$~s is at most $0.622$\% and peak error remains below $2.402$\%. This check concerns the time-dependent coupling realisation. It does not validate a pressure-domain render with moving apertures.

\subsection{Statistical closure and attenuation residuals}

\begin{table}[t]
\centering
\caption{ Mean absolute port-energy, cross-correlation, and attenuation residuals, in parts per million of initial energy per update, for eight different noise starts.}
\label{tab:closure-mae}
\begin{tabular}{lllrrr}
\hline
Loss & Topology & Feedback & Port ($\mathbf r_\mathrm p$) & Cross ($\mathbf r_\mathrm c$) & Atten. ($\mathbf r_\mathrm a$)\\
\hline
Lossless & Chain & Fixed & 1.760 & 9.069 & 0. \\
Lossless & Chain & TV & 1.606 & 6.739 & 0. \\
Lossless & Complete & Fixed & 1.871 & 9.655 & 0. \\
Lossless & Complete & TV & 1.738 & 7.269 & 0. \\
Lossy & Chain & Fixed & 0.375 & 1.205 & 0.277 \\
Lossy & Chain & TV & 0.364 & 0.989 & 0.282 \\
Lossy & Complete & Fixed & 0.380 & 1.138 & 0.303 \\
Lossy & Complete & TV & 0.367 & 0.966 & 0.306 \\
\hline
\end{tabular}
\end{table}

To evaluate the error of going from the energy model to a pressure-domain implementation, we evaluated the port-energy, cross-correlation, and attenuation residuals as described in Appendix~\ref{app:closure_error} for the chain and complete topologies, with and without absorption, under fixed and time-varying feedback. For each source room,
we averaged the signed residuals over $8$ different noise starts. Table~\ref{tab:closure-mae} reports their mean absolute magnitude, averaged over all receiving rooms, for all source rooms and time updates from $0-3$~s. Cross-correlation ($\mathbf r_\mathrm{c})$ is the largest mean absolute residual in every condition. Time-varying modulation reduces the cross correlation residual in both lossy and lossless cases.


\section{Conclusion}
\label{sec:conclusion}
We derived a coupling matrix in a GFDN model of connected rooms by matching expected energy exchange rates of the underlying SA model. Exact matching of the lossless GFDN's   
and the SA energy system matrices requires  aggregate delays in individual GFDN groups proportional to volumes of corresponding rooms. Aperture conductances determine an exact two-room match of the GFDN's system matrix and an approximate multi-room match up to leading order. We explicitly distinguish coupling rate mismatch errors from statistical closure errors. The latter arises from local non-uniformity of outgoing port energy and non-zero inter-group correlations. 

Noise-filled independent initial states provide a controlled diffuse start. However, it does not guarantee decorrelation among inter-group states in subsequent time updates. 
Time variation of the intra-group feedback matrices substantially improves agreement with SA trajectories across the tested matrices and source rooms, as a result of reducing the cross-correlation among inter-group states. Separating energy model coupling error from pressure-domain realisation  error explains why an orthogonal, correctly calibrated junction can still produce biased trajectories with fixed feedback matrices. 

The proposed network can be used for very efficient auralisation of coupled room acoustics for a large number of connected spaces with real-time geometry updates. Physical room accuracy, within-room spatial rendering and perceptual quality remain open for future work.



\appendices

\section{Proof of Lemma \ref{lemma:sa_symmetry}}
\label{app:common_slopes}

Let $\mathbf{x}$ be the square-root volume normalised energy density coordinates $\mathbf x=\mathbf D_{\mathrm V}^{1/2}\mathbf e$. They obey
\begin{equation}
\dot{\mathbf x}=\mathbf S_\Gamma\mathbf x,\qquad
\mathbf S_\Gamma =-\mathbf D_{\mathrm V}^{-1/2}\mathbf L_{\mathrm C}\mathbf D_{\mathrm V}^{-1/2}-\mathbf\Gamma.
\label{eq:symmetric_sa_generator}
\end{equation}
For $\mathbf x\in\mathbb R^N$, the quadratic form $\mathbf x^\top\mathbf S_\Gamma\mathbf x$ satisfies
\begin{equation}
\mathbf x^\top\mathbf S_\Gamma\mathbf x
={}
-\sum_{i<j}C_{ij}\left(\frac{x_i}{\sqrt{V_i}}-\frac{x_j}{\sqrt{V_j}}\right)^2
-\sum_i\gamma_i x_i^2\leq0, ~.
\label{eq:sa_quadratic_form}
\end{equation}
%


%
\noindent
Thus, $\mathbf S_\Gamma$ is symmetric negative semidefinite. In a connected lossless 
case, equality holds only when $x_i/\sqrt{V_i}$ is constant, so the nullspace of 
$\mathbf S_0$, where $\mathbf S_0$ denotes $\mathbf S_\Gamma$ at $\mathbf\Gamma=\mathbf0$, is spanned by $\mathbf r$ with $r_i=\sqrt{V_i}$. There is exactly one zero eigenvalue, and all other eigenvalues are strictly negative. If 
there is a room with $\gamma_i>0$, equality requires $\mathbf x=\mathbf0$ and $\mathbf S_\Gamma$ is negative definite.

The matrices $\mathbf S_\Gamma$, $\mathbf Q-\mathbf{\Gamma}$ and $\mathbf Q_{\mathrm E}-\mathbf{\Gamma}$, are similar, since $(\mathbf Q-\mathbf\Gamma) = \mathbf D_{\mathrm V}^{-\frac{1}{2}} \mathbf S_\Gamma \mathbf D_{\mathrm V}^{\frac{1}{2}}$ and
$(\mathbf Q_{\mathrm E}-\mathbf\Gamma)=\mathbf D_{\mathrm V}^{\frac{1}{2}}\mathbf S_{\mathrm \Gamma}\mathbf D_{\mathrm V}^{-\frac{1}{2}}$; hence, they have the same eigenvalues. Moreover, due to the specific similarity relationships, the null-spaces of
 $\mathbf Q$ and $\mathbf Q_{\mathrm E}$ are spanned by $\mathbf{v}$ and $\mathbf{1}$, with $v_i=V_i$.

\section{Energy conservation}
\label{app:energy_preserve}
The aperture Laplacian satisfies $\mathbf L_{\mathrm C}\mathbf1=\mathbf0$ and is symmetric for reciprocal apertures, hence $\mathbf1^\top\mathbf L_{\mathrm C}=\mathbf0^\top$. From this we can derive, $\mathbf {Q1} = -\mathbf{D}^{-1}_\mathrm V\mathbf{L}_\mathrm C \mathbf{1} = \mathbf{0}$, and 
$\mathbf{1}^\top \mathbf Q_\mathrm E = -\mathbf{1}^\top \mathbf{L}_\mathrm C \mathbf D^{-1}_\mathrm V = \mathbf 0^\top$. Summing the room-energy derivatives gives
\begin{equation}
\begin{aligned}
\dot E_{\mathrm{total}} &= \mathbf{1}^\top \dot{\mathbf{E}} = \mathbf{1}^\top \mathbf{D}_\mathrm{V}\dot{\mathbf e} \\
&=-\mathbf1^\top\mathbf L_{\mathrm C}\mathbf e-\mathbf1^\top\mathbf\Gamma\mathbf D_\mathrm{V}\mathbf e\\
&=-\mathbf1^\top\mathbf L_{\mathrm C}\mathbf e-\mathbf1^\top\mathbf\Gamma \mathbf E \\
&=-\sum_i\gamma_iE_i\leq0.
\end{aligned}
\end{equation}
Thus total physical room energy is conserved without absorption and is non-increasing with absorption.

\section{Transition kernel}
\label{app:row_stochastic}
The  matrix $ \mathbf Q=-\mathbf D_{\mathrm V}^{-1}\mathbf L_{\mathrm C}~$ has non-negative off-diagonal entries. Let $\eta$ be a constant such that $\eta\geq\max_i(-Q_{ii})$. Then $\mathbf Q+\eta\mathbf I$ is entry-wise non-negative, so the power series of its exponential  gives
\begin{equation}
\mathbf P=e^{-\eta\Delta t}\exp[(\mathbf Q+\eta\mathbf I)\Delta t] = \exp(\mathbf Q \Delta t)\geq0
\end{equation}
entry-wise.
Since $\mathbf Q\mathbf1=\mathbf0$, the same series yields $\mathbf P\mathbf1=\mathbf1$. Hence, $\mathbf P$ is row-stochastic. Further,
\begin{equation}
    \begin{aligned}
        \mathbf1^\top\mathbf D_{\mathrm V}\mathbf P &= \mathbf{1^\top}\mathbf D_\mathrm V \exp(\mathbf Q\Delta t)\\
        &=\mathbf 1^\top \mathbf D_{\mathrm V} \left(\mathbf I + \sum_{k=1}^\infty \frac{(\mathbf Q \Delta t)^k}{k!} \right) \\
        &= \mathbf 1 ^\top \left(\mathbf D_\mathrm V - \mathbf L_\mathrm C \sum_{k=1}^\infty \frac{\mathbf Q^{k-1}\Delta t^k}{k!} \right) \\
        &=  \mathbf 1 ^\top \mathbf D_\mathrm V \quad \mathrm{since} \quad \mathbf 1 ^\top \mathbf L_\mathrm C = \mathbf 0^\top.
    \end{aligned}
\end{equation}
 Thus, $\mathbf P_{\mathrm E}=\mathbf D_{\mathrm V}\mathbf P\mathbf D_{\mathrm V}^{-1}$ is nonnegative and column-stochastic, since $\mathbf 1^\top \mathbf P_{\mathrm E}= \mathbf 1^\top \mathbf D_{\mathrm V}  \mathbf D_{\mathrm V}^{-1} = \mathbf {1}^\top$.


\section{Pressure-domain error decomposition}
\label{app:closure_error}
Let $W_i=\mathbb E\|\mathbf w_i\|^2=\mathbb E\|\mathbf d_i\|^2$, $W_{\mathrm a,i}=\mathbb E\|\mathbf w_{\mathrm a,i}\|^2$, and $Z_i=\mathbb E\|\mathbf z_i\|^2$ denote outgoing energy before attenuation, outgoing energy after attenuation, and energy written into group $i$, respectively, and let
$\mathbf W=[W_1,\ldots, W_N]^T$, $\mathbf W_{\mathrm a}=[W_{a,1},\ldots, W_{a,N}]^T$ and $\mathbf{Z} =[Z_1,\ldots, Z_N]^T$.

It follows from \eqref{eq:FDN_incident_energy} that the per-sample lossless GFDN energy increment is
\begin{equation}
\begin{aligned}
\label{eq:exact_energy_balance}
\Delta\mathbf E =\mathbf E^{\mathrm{FDN}}[n+1]-\mathbf E^{\mathrm{FDN}}[n] =\mathbf Z-\mathbf W~.
\end{aligned}
\end{equation}
Now let us consider a GFDN with attenuation. Define the cross-term residual after attenuation, $\mathbf{r}_\mathrm{c}$, as
\begin{equation}
\label{eq:cross_corr_error}
\mathbf r_{\mathrm c} = \mathbf Z - \mathbf \Phi^{\odot 2}\mathbf W_{\mathrm a}.
\end{equation}
Substituting \eqref{eq:cross_corr_error} into the lossless increase in GFDN energy in \eqref{eq:exact_energy_balance}, followed by adding and subtracting $\mathbf{\Phi}^{\odot 2}\mathbf W$, gives
\begin{equation}
\begin{aligned}
\label{eq:lossless_energy_balance_with_attn}
\Delta\mathbf E
&=\mathbf \Phi^{\odot 2}\mathbf W_{\mathrm a}-\mathbf W
  +\mathbf r_{\mathrm c}\\
&=(\mathbf \Phi^{\odot 2}-\mathbf I)\mathbf W
  +\mathbf \Phi^{\odot 2}(\mathbf W_{\mathrm a}-\mathbf W)
  +\mathbf r_{\mathrm c}~.
\end{aligned}
\end{equation}

Under uniform local cell second moments, the predicted outgoing energy from \eqref{eq:FDN_incident_energy} is
\begin{equation}
\mathbf W_{\mathrm{uni}}
:=K\mathbf D_\tau^{-1}\mathbf E~.
\end{equation}
Separating the actual outgoing energy into this prediction and its discrepancy yields
\begin{equation}
\begin{aligned}
(\mathbf \Phi^{\odot 2}-\mathbf I)\mathbf W
&=(\mathbf \Phi^{\odot 2}-\mathbf I) (\mathbf W_{\mathrm{uni}} + \mathbf W - \mathbf W_{\mathrm{uni}}) \\
&= (\mathbf \Phi^{\odot 2} - \mathbf I) \mathbf W_\mathrm{uni} + \mathbf r_\mathrm{p}~.
\end{aligned}
\end{equation}
Consequently, the port-energy residual, $\mathbf r_\mathrm p$, is
\begin{equation}
\label{eq:port_energy_error}
\mathbf r_{\mathrm p}
=(\mathbf \Phi^{\odot 2}-\mathbf I)
\left(\mathbf W-K\mathbf D_\tau^{-1}\mathbf E\right).
\end{equation}
It measures the effect of the outgoing-energy approximation on net inter-group exchange.

 For the audio period $\Delta t=1/f_{\mathrm s}$, it follows from  (\ref{eq:gfdn_energy_generator}) that
\begin{equation}
\label{eq:lossless_gfdn_generator}
\begin{aligned}
\Delta t\mathbf Q_{\mathrm{E,GFDN}}\mathbf E
&=K(\mathbf \Phi^{\odot 2}-\mathbf I)\mathbf D_\tau^{-1}\mathbf E\\
&=(\mathbf \Phi^{\odot 2}-\mathbf I)\mathbf W_{\mathrm{uni}}~.
\end{aligned}
\end{equation}

The actual attenuation contribution to the increment, $\Delta \mathbf E$, is
$\mathbf \Phi^{\odot 2}(\mathbf W_{\mathrm a}-\mathbf W)$ from \eqref{eq:lossless_energy_balance_with_attn}, whereas the
continuous closed energy model predicts $-\Delta t\,\mathbf\Gamma\mathbf E$ over one audio step.
Their difference defines the attenuation residual,
\begin{equation}
\begin{aligned}
\label{eq:attenuation_error}
\mathbf r_{\mathrm a}
&= \mathbf \Phi^{\odot 2}(\mathbf W_{\mathrm a}-\mathbf W)
- (-\Delta t\,\mathbf\Gamma\mathbf E)~.
\end{aligned}
\end{equation}

Substituting \eqref{eq:port_energy_error}, \eqref{eq:lossless_gfdn_generator} and \eqref{eq:attenuation_error} in \eqref{eq:lossless_energy_balance_with_attn}  gives the exact decomposition,
\begin{equation}
\begin{aligned}
\Delta\mathbf E &= \Delta t \mathbf Q_\mathrm{E, GFDN} \mathbf E + \mathbf r_\mathrm{p} + \mathbf r_\mathrm a - \Delta t \mathbf {\Gamma E} + \mathbf r_\mathrm c \\
&=\Delta t
(\mathbf Q_{\mathrm{E,GFDN}}-\mathbf\Gamma)\mathbf E +\mathbf r_{\mathrm p}
+\mathbf r_{\mathrm c}
+\mathbf r_{\mathrm a}.
\end{aligned}
\end{equation}

Thus, with
$\mathbf T_{\mathrm E}
=\mathbf I+\Delta t
(\mathbf Q_{\mathrm{E,GFDN}}-\mathbf\Gamma)$,
\begin{equation}
\label{eq:closure_residuals}
\begin{aligned}
\mathbf E^{\mathrm{FDN}}[n+1]
=\mathbf T_{\mathrm E}\mathbf E^{\mathrm{FDN}}[n] +\mathbf r_{\mathrm p}[n]
+\mathbf r_{\mathrm c}[n]
+\mathbf r_{\mathrm a}[n]~.
\end{aligned}
\end{equation}

Here, $\mathbf r_{\mathrm p}$ measures the failure of representative outgoing port energy due to failure of locally uniform second moments assumption, $\mathbf r_{\mathrm c}$ is the cross-term contribution after attenuation, and $\mathbf r_{\mathrm a}$ compares traversal losses with the closed energy model's continuous absorption rate. The corrections are signed and can cancel. Thus, their MAEs cannot be summed.

\section{GFDN state update equation}
\label{app:fdn_steady_state_energy}
Let $\mathbf{s}[n]$ be the vector of  stored samples 
$\mathbf s[n]=(\mathbf s_1[n]^\top,\ldots,\mathbf s_N[n]^\top)^\top$. For a source-free lossless network, $\mathbf s[n+1]=\mathbf U[n]\mathbf s[n]$. Let $\mathbf S_i$ shift the internal cells of group $i$, $\mathbf T_i$ select its $K$ outgoing cells, and $\mathbf J_i$ write $K$ new cells at the line inputs. The update blocks are
\begin{equation}
\mathbf U_{ij}[n]=\begin{cases}
\mathbf S_i+\Phi_{ii}\mathbf J_i\mathbf M_i[n]\mathbf T_i,&i=j,\\
\Phi_{ij}\mathbf J_i\mathbf M_j[n]\mathbf T_j,&i\ne j.
\end{cases}
\end{equation}
Only the new line-input samples are scattered; the other cells shift with coefficient one. The port vectors undergo the orthogonal feedback $\tilde{\mathbf A}[n]$, so $\mathbf U[n]$ preserves the stored-state norm.

For a prescribed update sequence, the full second moment $\mathbf\Sigma[n]=\mathbb E(\mathbf s[n]\mathbf s[n]^\top)$ obeys
\begin{equation}
\mathbf\Sigma[n+1]=\mathbf U[n]\mathbf\Sigma[n]\mathbf U[n]^\top.
\label{eq:full_covariance}
\end{equation}
Consequently, a uniform cell second moment, $\mathbf\Sigma=\sigma^2\mathbf I$, is invariant, i.e, $\mathbf \Sigma[n] = \sigma^2\mathbf I \ \forall \   n$, and gives $E_i^{\rm FDN}(\infty)=\tau_i\sigma^2$. With volume-proportional storage, its room-energy fractions equal the SA equilibrium fractions. The invariance of isotropic second moment establishes consistency
with the SA equilibrium, rather than convergence to that state from arbitrary initial conditions.


\bibliographystyle{IEEEtran}
\bibliography{refs-joint-revision}

\end{document}